\documentclass[fleqn,usenatbib]{mnras}

\usepackage{newtxtext,newtxmath}
\usepackage[T1]{fontenc}
\usepackage{multirow,bigdelim,dcolumn,booktabs}
\usepackage[footnotesize,it,centerlast]{caption}

\DeclareRobustCommand{\VAN}[3]{#2}
\let\VANthebibliography\thebibliography
\def\thebibliography{\DeclareRobustCommand{\VAN}[3]{##3}\VANthebibliography}

\usepackage{graphicx}	
\usepackage{amsmath}	
\usepackage[version=3]{mhchem}
\usepackage{orcidlink}
\usepackage[utf8]{inputenc}

\newcommand{\IRASFAUSTcomp}  {NGC~1333 IRAS~4A}
\newcommand{\IRASFAUST}  {IRAS~4A}

\newcommand{\verbatimfont}[1]{\def\verbatim@font{#1}}%

\newcommand{\RDv}{R_{\text{\raisebox{-0.2ex}{$\scriptstyle \mathrm{D}$}}}^{\text{\raisebox{-0.4ex}{$\scriptstyle \ce{N2H+}$}}}%
}
\newcommand{\RDhco}{R_{\text{\raisebox{-0.2ex}{$\scriptstyle \mathrm{D}$}}}^{\text{\raisebox{-0.4ex}{$\scriptstyle \ce{HCO+}$}}}%
}
\newcommand{\RDh}{R_{\text{\raisebox{-0.2ex}{$\scriptstyle \mathrm{D}$}}}^{\text{\raisebox{-0.4ex}{$\scriptstyle \ce{H3+}$}}}%
}

\newcommand{\Rhn}{R_{\text{\raisebox{-0.2ex}{$\scriptstyle \ce{HCO+}$}}}^{\text{\raisebox{-0.4ex}{$\scriptstyle \ce{N2H+}$}}}%
}

\newcommand{\Rdd}{R_{\text{\raisebox{-0.2ex}{$\scriptstyle \ce{DCO+}$}}}^{\text{\raisebox{-0.4ex}{$\scriptstyle \ce{N2D+}$}}}%
}

\newcommand{\orcid}[1]{\unskip\protect\href{https://orcid.org/#1}{\protect\includegraphics[width=8pt,clip]{logo_orcid}}}

\title[{\rm FAUST~XXXIII. N$_2$} abundance]{FAUST~XXXIII. A novel method to derive N$_2$ abundance in cold molecular environments}

\author[G. Sabatini et al.]{G. Sabatini~\orcidlink{0000-0002-6428-9806},$^{1}$\thanks{E-mail: giovanni.sabatini@inaf.it}
C. Ceccarelli~\orcidlink{0000-0001-9664-6292},$^{2, 1}$
L.~Podio~\orcidlink{0000-0003-2733-5372},$^{1}$
C.~Codella~\orcidlink{0000-0003-1514-3074},$^{1}$
S.~Bovino~\orcidlink{0000-0003-2814-6688},$^{3,4,1}$
C.~J.~Chandler~\orcidlink{0000-0002-7570-5596},$^{5}$\and
M.~De Simone~\orcidlink{0000-0001-5659-0140},$^{6,1}$
N.~Sakai~\orcidlink{0000-0002-3297-4497},$^{7}$
B.~Svoboda~\orcidlink{0000-0002-8502-6431},$^{5}$
P.~Ugliengo~\orcidlink{0000-0001-8886-9832},$^{8}$
E.~Bianchi~\orcidlink{0000-0001-9249-7082},$^{1}$
M.~Bouvier~\orcidlink{0000-0003-0167-0746},$^{9}$
L.~Chahine~\orcidlink{0000-0003-3364-5094},$^{2}$\and
L.~Loinard~\orcidlink{0000-0002-5635-3345},$^{10,11}$
A.~L\'{o}pez-Sepulcre~\orcidlink{0000-0002-6729-3640},$^{2, 12}$
Y.~Oya~\orcidlink{0000-0002-0197-8751},$^{13}$
C.~Vastel~\orcidlink{0000-0001-8211-6469},$^{14}$
Z.~E.~Zhang~\orcidlink{0000-0002-9927-2705},$^{7}$
S.~Yamamoto~\orcidlink{0000-0002-9865-0970}$^{15}$\\
$^{1}$INAF, Osservatorio Astrofisico di Arcetri, Largo E. Fermi 5, I-50125, Firenze, Italy;\\
$^{2}$Univ. Grenoble Alpes, CNRS, IPAG, 38000 Grenoble, France\\
$^{3}$Department of Chemistry, Sapienza University of Rome, P.le Aldo Moro 5, I-00185 Rome, Italy\\
$^{4}$Departamento de Astronom\'{\i}a, Facultad Ciencias F\'{\i}sicas y Matem\'{a}ticas, Universidad de Concepci\'{o}n\\
Av. Esteban Iturra s/n Barrio Universitario, Casilla 160, Concepci\'{o}n, Chile\\
$^{5}$National Radio Astronomy Observatory, PO Box O, Socorro, NM 87801, USA\\
$^{6}$European Southern Observatory, Karl-Schwarzschild-Strasse 2 D-85748 Garching bei Munchen, Germany\\
$^{7}$RIKEN Cluster for Pioneering Research, 2-1, Hirosawa, Wako-shi, Saitama 351-0198, Japan\\
$^{8}$Dipartimento di Chimica and Nanostructured Interfaces and Surfaces (NIS) Centre, Università degli Studi di Torino, via P. Giuria 7, I-10125 Torino, Italy\\
$^{9}$Leiden Observatory, Leiden University, P.O. Box 9513, NL-2300 RA Leiden, The Netherlands\\
$^{10}$Instituto de Radioastronom\'{\i}a y Astrof\'{\i}sica, Universidad Nacional Aut\'{o}noma de M\'{e}xico, 58341 Morelia, Mexico\\
$^{11}$Black Hole Initiative at Harvard University, 20 Garden Street, Cambridge, MA 02138, USA\\
$^{12}$Institut de Radioastronomie Millimetrique (IRAM), F-38406 Saint-Martin d'Hères, France\\
$^{13}$Yukawa Institute for Theoretical Physics, Kyoto University Oiwake-cho, Kitashirakawa, Sakyo-ku, Kyoto-shi, Kyoto-fu 606-8502, Japan\\
$^{14}$IRAP, Universit\'{e} de Toulouse, CNRS, UPS, CNES, Toulouse, F-31400, France\\
$^{15}$SOKENDAI, Shonan Village, Hayama, Kanagawa 240-0193, Japan
}

\date{Accepted 2026 November 11. Received 2026 November 11; in original form 2026 September 17}

\pubyear{\the\year{}}

\begin{document}
\label{firstpage}
\pagerange{\pageref{firstpage}--\pageref{lastpage}}
\maketitle

\begin{abstract} 
Molecular nitrogen is a crucial potential nitrogen reservoir in the molecular interstellar medium.
Unfortunately, its abundance cannot be readily determined from rotational or infrared rovibrational line observations because the \ce{N2} centrosymmetric homonuclear structure makes electric-dipole transitions forbidden, restricting \ce{N2} detection to absorption lines in the far-ultraviolet, where nitrogen is mostly atomic. 
We present a novel analytical method to determine the abundance of \ce{N2} in cold (10--50~K) molecular environments. 
It is based on the observations of \ce{N2H+}, \ce{H^{13}CO+}, \ce{N2D+}, \ce{DCO+}, and \ce{C^{18}O} and the exploitation of their well-established formation and destruction pathways.
We apply the method to the ALMA Large Program FAUST observations of the solar-like protostellar system NGC 1333 IRAS~4A and 
show that the gaseous \ce{N2} is the dominant reservoir of nitrogen in its cold ($\sim25$ K) envelope.
In addition, the \ce{N2}/CO abundance ratio increases inwards from 0.2 to 2 because of the gradual CO freeze-out at larger temperatures than \ce{N2}.
A simplified model that adopts the recently calculated CO binding energy distribution along with that of \ce{N2} reproduces remarkably well the observed \ce{N2}/CO as a function of the envelope radius.
\end{abstract}




\section{Introduction}\label{sec1:intro}
\begin{table*}
    \caption{Rate constants of the reactions involved in the derivation of the gaseous N$_2$/CO abundance ratio (Sect.~\ref{sec:methodN2} and App.~\ref{App:derivation}).}
\begin{center}
            \begin{tabular}{c|c|c|cccc|l}
    \hline
      ID &  Reaction & Rate & $\alpha$ & $\beta$ & $\gamma$ & $T$ range & Refs.\\
            &     & Constant & [cm$^3$s$^{-1}$] &  & [K]    & [K]  & \\
    \midrule 
R1a & \ce{H3+ + N2 -> N2H+ + H2}   & \multirow{2}{*}{$k_1$} & \multirow{2}{*}{1.30$\times$10$^{-9}$} & \multirow{2}{*}{0}     & \multirow{2}{*}{0}    &         & \multirow{2}{*}{\cite{Marquette1989}}\\
R1b & \ce{H2D+ + N2 -> N2D+ + H2}  &                        &                                        &                        &                       &         & \\
R2a & \ce{H3+ + CO -> HCO+ + H2}   & \multirow{2}{*}{$k_2$} & \multirow{2}{*}{1.54$\times$10$^{-9}$} & \multirow{2}{*}{-0.17} & \multirow{2}{*}{-3.4} &         & \multirow{2}{*}{\cite{Saito21}}\\
R2b & \ce{H2D+ + CO -> DCO+ + H2}  &                        &                                        &                        &                       &         & \\
R3 & \ce{N2H+ + CO -> HCO+ + N2}   & $k_3$                  & 8.80$\times$10$^{-10}$                 & 0                      & 0                     &         & \cite{Bohme80} \\
R4 & \ce{H3+ + HD -> H2D+ + H2}    & $k_4$                  & 1.98$\times$10$^{-9}$                  & 0                      & 0                     &         & \multirow{2}{*}{\cite{Hugo09, Jimenez-Redondo2024}}\\
R5 & \ce{H2D+ + H2 -> H3+ + HD}    & $k_5 = 2k_4$                  & 3.97$\times$10$^{-9}$                  & 0                      & 232                   &         & \\
R6 & \ce{N2H+ + e^- -> N2 + H}     & $\beta_1$              & 3.26$\times$10$^{-7}$                  & -0.06                  & 0                     & 80--240 & \cite{Shapko20}\\
R7 & \ce{HCO+ + e^- -> CO + H}     & $\beta_2$              & 1.32$\times$10$^{-7}$                  & -0.52                  & 0                     & 80--240 & \cite{Kassayova25}\\
R8 & \ce{H2D+ + e^- -> [products]}$^{(*)}$ & $\beta_3$              & 3.15$\times$10$^{-8}$                  & -0.63                  & -2.424  & 10--100 &  \cite{Plavsil17,Znotins25}\\ 
         \hline
    \end{tabular}
\begin{flushleft} 
{\bf Notes:} Rate constants given in the format: $k=\alpha\left({T/\rm{300~K}}\right)^{\beta}{\rm exp}[-\gamma/T]$. 
$^{(*)}$ given by the sum of rates producing \ce{HD + H}, \ce{H2 + D}, and \ce{H + H + D}. 
Temperature range indicates where they were studied by the authors reported in the last column. 
Appendix~\ref{appendix:rate_constants} describes the adopted rate constants also in the $T$-range of interest in this work. Note that R4 and R5 assume that \ce{H2} is mainly in the $para$-form (see App.~\ref{App:reactions}).
\end{flushleft}
    \label{tab:reactions}
\end{center}
\end{table*}

Nitrogen is the fifth most abundant element in the local interstellar medium (ISM), with an abundance of ${\rm [N/H] \sim} 6.8\times10^{-5}$ estimated from nearby stars \citep{Asplund09, Hinkel14}.
In diffuse clouds, N is in the ionised form where also H is ionised (e.g. \ce{HII} regions) and neutral in the neutral medium.
In the molecular ISM, nitrogen is distributed in three main reservoirs: neutral nitrogen (\ce{NI}), molecular nitrogen (\ce{N2}), and ammonia (\ce{NH3}) which is frozen into the dust grain mantles in relatively cold ($\lesssim$100~K) environments \citep[e.g.][]{Caselli12b, LeGal14, Caselli22}.
Although \ce{NH3} can be observed both in the gas and solid phases and its abundance estimated (e.g. \citealt{Dartois01, Oberg11, DeSimone22b, vanGelder24}), neither atomic N nor \ce{N2} is directly observable in cold media.
Neutral nitrogen does not possess fine structure lines, so it can only be observed towards diffuse atomic clouds via ultraviolet transitions. 
Likewise, \ce{N2} does not possess allowed rotational or rovibrational transitions, because its centrosymmetric homonuclear structure makes electric-dipole transitions forbidden, and it can only be observed in absorption in the far-ultraviolet (FUV).
Indeed, the first detection of \ce{N2} was obtained in the FUV towards a diffuse cloud, where a small amount of \ce{N2} is also present \citep{Knauth04}.
After more than two decades, this is the only direct measure of the abundance of \ce{N2} relative to H$_2$, $X(\ce{N2})$, in a cloud in which atomic N is more abundant.
In summary, no direct measurements of N and \ce{N2} exist in cold molecular clouds.

An indirect measurement of $X(\ce{N2})$ could be obtained from $X$(\ce{N2H+}) \citep[e.g.][]{McGonagle90, Womack92, Flower06b, Maret06}, but it would require knowing $X$(\ce{H3+}), which is undetectable in cold molecular media.

Knowing the nitrogen reservoirs is mandatory to fully understand N-chemistry and the formation of less abundant N-bearing molecules \citep[e.g.][]{LeGal14}.
In this Letter, we propose a new indirect, robust method to measure $X(\ce{N2})$ in cold media, using observations of \ce{C^{18}O}, \ce{H^{13}CO+}, \ce{DCO+}, \ce{N2H+}, and \ce{N2D+} emission.
We apply this method to the protobinary system \IRASFAUSTcomp~(hereafter IRAS~4A), observed as part of the ALMA Large Program FAUST \citep[``Fifty AU STudy of the chemistry in the disk/envelope system of Solar-like protostars'';][]{Codella21}. This source has been studied in great detail by FAUST to carefully separate the outflow cavities and shocks from the molecular envelope (\citealt{Chahine24a, Chahine24b, DeSimone24, Frediani25}). Finally, all the aforementioned tracers show bright and extended emission in this system, providing a clear region where to derive $X(\text{N}_2)$.

\section{NGC~1333~IRAS~4A: properties and observations}\label{sec2:data}

IRAS~4A is located in the Perseus molecular cloud at a distance of $299 \pm 15$~pc \citep{Zucker18}. The system consists of two Class~0 protostars IRAS~4A1 and IRAS~4A2 (hereafter A1 and A2), separated by a projected distance of $\sim$540~au and embedded within an envelope of $\sim$8~$M_{\odot}$ \citep{Maury19}. 
We adopted the luminosity of the two sources derived by \cite{Saury26}, that is based on the OCS emission around each of them, solving the problem of not having their separate Spectral Energy Distributions from which the luminosities are usually derived: 7.5$\pm$2.5~$L_{\odot}$ for A1 and 7$\pm$1~$L_{\odot}$ for A2.
Hot-corino chemistry was observed in both A2 \citep{Bottinelli04, Frediani25} and A1 \citep[][]{DeSimone20}. The multiple outflows driven by A1 and A2 have been extensively studied \citep[e.g.][]{Podio21}, unveiling their cavities \citep{Chahine24a,Chahine24b} and the base of the disc wind \citep{DeSimone24}. 

ALMA observed IRAS~4A between October 2018 and August 2019 as part of FAUST \citep[2018.1.01205.L; PI: S. Yamamoto:][]{Codella21}, targeting the \ce{N2H+}~(1--0) line in Band 3 (85--101~GHz) and the \ce{DCO+}~(3--2), \ce{C^{18}O}~(2--1), \ce{N2D+}~(3--2), and \ce{H^{13}CO+}~(3--2) lines, covered by two spectral setups in Band 6 (214--234~GHz and 244--262~GHz). Appendix~\ref{App:data} summarises the ALMA configurations for both the 12- and 7-m arrays (Band 6 only), the spectral setups (Tab.~\ref{tab:obs_ALMA}), and the properties of the analysed lines (Tab.~\ref{tab:line_properties}). Data were imaged at native angular resolutions listed in Tab.~\ref{tab:obs_ALMA} ($\sim$70~au at the source distance), and were then smoothed to a common resolution of 0.45~arcsec ($\sim$135~au) to improve the signal-to-noise ratio. The continuum map at 1.3~mm achieved an rms of $\sim$0.17~mJy~beam$^{-1}$, while the average rms of the line cubes are listed in Tab.~\ref{tab:line_properties}, with a flux calibration accuracy within 10\%. A full  description of the data reduction and FAUST self-calibration pipeline is provided in App.~\ref{App:data}.


\section{Derivation of {\rm N$_2$/CO} in cold molecular envelopes}\label{sec:methodN2}
Our method for deriving the \ce{N2}/\ce{CO} abundance ratio is based on observations of \ce{C^{18}O} and four molecular ions (\ce{H^{13}CO+}, \ce{DCO+}, \ce{N2H+}, and \ce{N2D+}; Tab.~\ref{tab:line_properties}), from which the respective column densities, $N({\rm mol})$, can be derived. 
Assuming that the relevant species are approximately cospatial and a relatively uniform line-of-sight (LoS), it is possible to derive at the steady-state the \ce{N2} over \ce{CO} abundance ratio as a function of $\Rhn=N({\rm \ce{N2H+}})/N(\rm{\ce{HCO+}})$, exploiting the well-studied formation and destruction routes of these ions in cold ($\leq$50~K) molecular gas (Tab.~\ref{tab:reactions}).
As detailed in Appendix~\ref{App:derivation}, it holds:
\begin{equation} \label{eq:N2fromH}
    \frac{\ce{N2}}{\ce{CO}} = \Rhn ~\frac{k_2}{k_1}
          \frac{\beta_1 ~N({\rm e^-}) + k_3 ~N(\ce{CO})}{\beta_2 ~N({\rm e^-}) - \Rhn ~k_3~N(\ce{CO})} 
\end{equation}
where $k_1$, $k_2$, and $k_3$ are the rate constants of the reactions involving \ce{N2H+} and \ce{HCO+}, $\beta_1$ and $\beta_2$ are the rates of the dissociative recombination of \ce{N2H+} and \ce{HCO+}, respectively, $N({\rm CO})$ and $N({\rm e^-})$ are the column densities of CO and of free electrons. 
A similar equation holds when considering the chemistry of \ce{N2D+} and \ce{DCO+} (App.~\ref{App:derivation}). 

In Eq.~(\ref{eq:N2fromH}), the reaction rate constants are known from the literature, and $\Rhn$ and $N(\ce{CO})$ are inferred from the observed molecular species \ce{N2H+} and \ce{H^{13}CO+}, and \ce{C^{18}O} (Sect.~\ref{sec4.2:Ncol_obs}). The only unknown quantity is $N({\rm e^-})$, which is derived here using the formation and destruction routes of \ce{H2D+} (R1b, R2b, R4, R5, and R8 in Tab.~\ref{tab:reactions}):
\begin{equation}\label{eq:Ne}
        N({\rm e^-}) = \left(
       \frac{A_{\rm D}K_{\rm f}}{2\RDh} - k_{\ce{1}}N(\ce{N2}) 
- k_{\rm 2}N({\rm CO}) - K_{\rm f}~{\rm exp}{\left[\frac{-\gamma}{T_{\rm gas}}\right]}
               \right)
          \beta_3^{-1}
\end{equation}
where $A_{\rm D}\sim$2.5$\times$10$^{-5}$ is the cosmic [D/H] abundance \cite{Cooke18}, $\gamma$ is the exothermal energy of R5 in Tab.~\ref{tab:reactions}, $K_{\rm f} = 2~N(\ce{H2})~k_4$, where $N(\ce{H2})$ is the H$_2$ column density and $k_4$ is the rate constant of R4 in Tab.~\ref{tab:reactions} (note that the last term of Eq.~(\ref{eq:Ne}) refers to R5 where $k_5 = 2\times k_4~{\rm exp}[{-\gamma/T}]$), $\beta_3$ is the rate of the dissociative recombination of \ce{H2D+}, and the column density ratio between \ce{H2D+} and \ce{H3+}, $\RDh$, is defined as $\RDh = (3\RDv)/(1 - 2 \RDv)$, where $\RDv = N(\ce{N2D+})/N(\ce{N2H+})$.
Eq.~(\ref{eq:Ne}) depends on: ($i$) the reaction rate constants listed in Tab.~\ref{tab:reactions}; ($ii$) the column densities of the observed species, $N(\ce{N2D+})$, $N(\ce{N2H+})$, and $N(\ce{CO})$ (see Sect.~\ref{sec4.2:Ncol_obs}); ($iii$) $N(\ce{H2})$, obtained from the dust continuum emission (see Sect.~\ref{sec4.1:NH2_obs}); ($iv$) the gas temperature, $T_{\rm gas}$, which is derived using the radial profile by \cite{Saury26}; and ($v$) $N$(\ce{N2}), computed via Eq.~(\ref{eq:N2fromH}). Finally, we note that assuming cospatiality among the different tracers may introduce systematic uncertainties. Indeed, \ce{HCO+} and \ce{DCO+} require gas-phase CO, whereas \ce{N2H+} and \ce{N2D+} preferentially trace colder, CO-depleted material. Furthermore, $N(\ce{H2})$ samples the entire LoS (see Sect.~\ref{sec4.3:N2_caveats}). Therefore, the derived $\ce{N2}/\ce{CO}$ ratio should be regarded as an LoS-averaged value under this approximation.

Different approximations of Eq.~(\ref{eq:Ne}) exist in the literature, starting from the pioneering work by \cite{Guelin77} and \cite{Caselli98}, with the most recent works by \cite{Petrashkevich24} and \cite{Pineda24}.
Nevertheless, it is worth highlighting that Eq.~(\ref{eq:Ne}) is correct when the deuteration is not so extreme that reaction \ce{H2D+ + HD -> D2H+ + H2} dominates the destruction of \ce{H2D+} \citep[followed by the formation of \ce{D3+}: see e.g.][]{Ceccarelli05,Ceccarelli14}. This corresponds to saying that $\RDv \ll 0.5$ (see $\RDh$). In addition, Eq.~(\ref{eq:Ne}) is strictly correct when the destruction of \ce{H2D+} is dominated by the reactions in Tab.~\ref{tab:reactions}, for example where \ce{CO} and/or \ce{N2} are the most abundant neutral species in the gas phase.

Therefore, Eq.~(\ref{eq:Ne}) is not correct in cold ($\lesssim$10~K) and extremely CO-depleted conditions \citep[e.g.][]{Walmsley04, Caselli22, Sabatini19, Sabatini22, Sabatini23}, which lead to the non-negligible production of \ce{D2H+} and \ce{D3+} \cite[e.g.][]{Phillips03,Caselli12b}, breaking the first condition. Furthermore, Eq.~(\ref{eq:Ne}) is not correct in warm gas ($\gtrsim$50 K), where other molecules (e.g. water) may become abundant and important channels of \ce{H2D+} destruction.

In practice, we determine $N$(\ce{N2}) in Eq.~(\ref{eq:N2fromH}) by finding the convergence point between the assumed and calculated values of $N(\ce{N2})$. 
First, we derive $N({\rm e^-})$ using Eq.~(\ref{eq:Ne}) over a range of assumed $N(\ce{N2})$ values. 
We then use the computed $N({\rm e^-})$ to derive the resulting $N(\ce{N2})$ using Eq.~(\ref{eq:N2fromH}). Finally, by varying the initial guess, we achieve convergence at the unique $N(\ce{N2})$ value that satisfies both Eq.~(\ref{eq:N2fromH}) and~(\ref{eq:Ne}). We stress that in this derivation we adopted the most up-to-date values for the rate constants (Tab.~\ref{tab:reactions}), as detailed in App.~\ref{appendix:rate_constants}.

\section{Results}\label{sec:results}
\subsection{Column density maps of \ce{H2}}\label{sec4.1:NH2_obs}

We used the FAUST Band~6 continuum emission at 1.3~mm to derive the beam-averaged $N$(\ce{H2})~map (e.g. \citealt{Schuller09}), as:
\begin{eqnarray}\label{eq:N_H2}
N(\ce{H2}) = \frac{F_{{\rm 1.3\:mm}}  \mathcal{D}}{B_{{\rm 1.3\:mm}}(T_{\rm dust}) \; \Omega_\mathrm{app} \; \kappa_{{\rm 1.3\:mm}} \; \mu_\mathrm{H_2} \; m_\mathrm{H}},
\label{eq:NH2}
\end{eqnarray}

\noindent where $\mathcal{D}$ is the gas-to-dust ratio, here assumed equal to 100, $m_\mathrm{H}$ is the mass of the hydrogen atom, $\mu_\mathrm{H_2}=2.8$ is the H$_2$ mean molecular weight, $\Omega_\mathrm{app}$ is the beam solid angle, and $B_{{\rm 1.3\:mm}}(T_{\rm dust})$ is the Planck function at 1.3 mm with a dust temperature $T_{\rm dust}$. In Eq.~(\ref{eq:N_H2}), we assumed $\kappa_{{\rm 1.3\:mm}}=0.9$ cm$^2$ g$^{-1}$, which corresponds to the dust opacity of thin grains covered by icy mantles at gas densities of 10$^6$ cm$^{-3}$ \citep{Ossenkopf94}. Finally, we adopt the $T_{\rm dust}(r)$ profile by \citet{Saury26}, adapted from \citet{Jorgensen02}: 
\begin{equation}\label{eq:temp_prof}
T_{\rm dust}(r) = 
31\left(\frac{L_{\rm A1, A2}}{\rm L_{\odot}} \right)^{1/4} \times \left( \frac{r}{115\,{\rm au}} \right)^{-\delta} \, {\rm K}
\end{equation}
\noindent with $\delta = 1$ for $r \le 115 \, {\rm au}$ and $\delta=0.5$ for $r > 115 \, {\rm au}$, and where $L_{\rm A1}$ and $L_{\rm A2}$ are the individual bolometric luminosities of the A1 and A2 protostars (Sect.~\ref{sec2:data}). 
Assuming radiative equilibrium governed by the Stefan-Boltzmann law and optically thin emission, the $T_{\rm dust}$ in each pixel with coordinates ($x_i, y_i$) can be expressed as $T_{\rm dust}(x_i, y_i) = \left[ T_{\rm dust}(r_{\rm A1})^4 + T_{\rm dust}(r_{\rm A2})^4 \right]^{0.25}$ where $r_{\rm A1}$ and $r_{\rm A2}$ are the projected distances from the pixel to A1 and A2 protostars, respectively.
On the scales of interest in this study (i.e. from $\sim$3000 to $\sim100$~au), we found $T_{\rm dust}$ ranging between 15 and 50~K. 
By propagating the uncertainties on $L_{\rm A1, A2}$ reported by \cite{Saury26}, we find a conservative uncertainty of $\sim$6\% in $T_{\mathrm{dust}}$ across the whole structure (see Fig.~\ref{fig:N-H2}).
The derived $N(\ce{H2})$ lie in the range $(0.2-4.4)\times 10^{24}$~cm$^{-2}$. A standard propagation of the errors in both the continuum and $T_{\rm dust}$ yields an average error of $\sim$12\% in the $N(\ce{H2})$ map. This uncertainty increases by a factor of $\sim$2--3 when the typical errors on $\kappa_{{\rm 1.3\:mm}}$ and $\mathcal{D}$ are taken into account (e.g. \citealt{Sabatini22, Morii23, Coletta25}). However, as discussed in Sect.~\ref{sec4.3:N2_caveats}, our methodology is independent of large variations in the assumed $N(\ce{H2})$.

\begin{figure*}
\centering
\includegraphics[width=0.9\hsize]{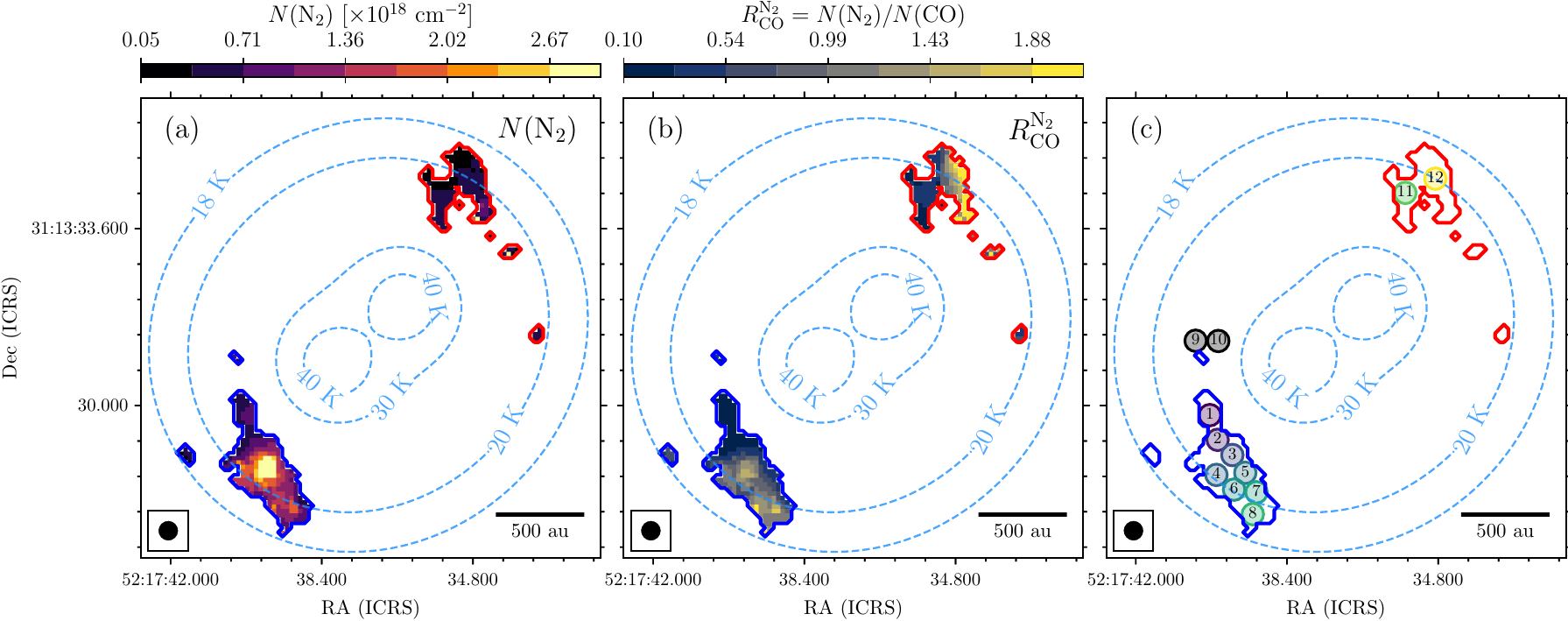}
\caption{Maps of (a) $\text{N}_2$ column density, and (b) $\text{N}_2/\text{CO}$ column density ratio towards the NGC 1333 IRAS 4A system. In panel (c), we report the position of the regions defined in Sect.~\ref{sec4.3:N2_caveats}. Dashed blue contours mark the iso-temperature levels at 18, 20, 30, and 40 K, described in Sect.~\ref{sec4.1:NH2_obs}. The blue and red contours delineate the regions where the physical quantities were derived using the respective red- and blueshifted velocity ranges presented in App.~\ref{App:results}. The synthesised beam and a reference spatial scale of 500~au are depicted in the bottom-left and bottom-right corners of each panel, respectively.}\label{fig:mainmaps}%
\end{figure*}

\subsection{Column density maps of observed molecular species}\label{sec4.2:Ncol_obs}
In order to apply the methodology described in Sect.~\ref{sec:methodN2}, we derived the $N({\rm mol})$ maps of \ce{C^{18}O}, \ce{H^{13}CO+}, \ce{DCO+}, \ce{N2H+}, and \ce{N2D+} towards the IRAS~4A~system.
We produced velocity-integrated intensity maps (0th~moment) of the observed transitions listed in Tab.~\ref{tab:line_properties}. To avoid the emission at systemic velocity ($V_{\rm sys}=6.8$~km s$^{-1}$; \citealt{Choi01}), which could suffer from filtering-out and absorption by cold material along the LoS, we integrated the cubes on selected red- and blueshifted velocity ranges, where the emission is detected above 7$\sigma$ (i.e. [+5.3, +6.5]~km s$^{-1}$ and [+7.1, +8.3]~km s$^{-1}$; Fig.~\ref{fig:spectra}). 

From the 0th~moment obtained in this way, we derived $N({\rm mol})$ under the assumption of local thermodynamic equilibrium (LTE), hence excitation temperature, $T_{\rm ex}$, equal to the gas temperature, $T_{\rm gas}$, and optically thin emission. The critical densities of the observed transitions at $T = 10$--30~K range from $n_{\rm cr} \sim 10^5$~cm$^{-3}$ (for $\mathrm{C^{18}O}$ and $\mathrm{N_2H^+}$) up to $\sim 10^6$~cm$^{-3}$ (for $\mathrm{DCO^+}$, $\mathrm{H^{13}CO^+}$, and $\mathrm{N_2D^+}$; see Tab.~\ref{tab:line_properties}). Since these values are well below the average $\rm H_2$ volume density estimated in the IRAS 4A envelope \cite[$n({\rm H_2}) \sim 10^7$~cm$^{-3}$:][]{Jorgensen02} the LTE assumption throughout the analysed region is well justified. In each pixel, $T_{\rm gas}$ is assumed to be equal to the $T_{\rm dust}$ calculated via Eq.~(\ref{eq:temp_prof}), because dust and gas are thermally coupled at the high densities of the envelope of IRAS~4A (see above).

Figs~\ref{fig:Ncol_molCO}--\ref{fig:Ncol_molN2} show the $N(\rm{mol})$ for the observed species: $N(\ce{C^{18}O}) = (0.2$--$6.0) \times 10^{15}$~cm$^{-2}$, $N(\ce{H^{13}CO+}) = (0.2$--$2.6) \times 10^{12}$~cm$^{-2}$, $N(\ce{DCO+}) = (0.2$--$1.8) \times 10^{12}$~cm$^{-2}$, $N(\ce{N2H+}) = (1.2$--$5.3) \times 10^{13}$~cm$^{-2}$, and $N(\ce{N2D+}) = (0.3$--$3.3) \times 10^{12}$~cm$^{-2}$. Taking into account only the errors on $T_{\rm gas}$ and the 0th-moments, the average error on $N({\rm mol})$ is $\sim$16 per cent. We assess the impact of the adopted assumptions on the final results through a conservative $\pm50$ per cent variation of $N({\rm mol})$ (Sect.~\ref{sec4.3:N2_caveats}).
We derived $N(\ce{CO})$ and $N(\ce{HCO+})$ from their isotopologues (\ce{C^{18}O} and \ce{H^{13}CO+}), assuming that the [\ce{C^{16}O}]/[\ce{C^{18}O}] and the [\ce{H^{12}CO+}]/[\ce{H^{13}CO+}] are equal to the elemental isotopic ratios $[\mathrm{^{16}O}/\mathrm{^{18}O}] = 531$ \citep{Wilson94} and $[\mathrm{^{12}C}/\mathrm{^{13}C}] = 63$ \citep{Jacob20}\footnote{Derived as $[\mathrm{^{16}O}/\mathrm{^{18}O}] = 58.8\:D_{\rm GC}+37.1$ and $[\mathrm{^{12}C}/\mathrm{^{13}C}] = 5.9\:D_{\rm GC}+13.3$, assuming a Galactic Centre distance $D_{\rm GC}=8.4$~kpc \citep{Reid14}.}.
The resulting column densities are
$N(\ce{CO}) = (0.1$--$3.3) \times 10^{18}$~cm$^{-2}$, and 
$N(\ce{HCO+}) = (0.1$--$1.6) \times 10^{14}$~cm$^{-2}$.

Fig.~\ref{fig:Ratios} shows the derived deuterium fractions for \ce{N2H+} and \ce{HCO+}, indicated as $\RDv$ and $\RDhco = N(\ce{DCO+})/N(\ce{HCO+})$, respectively. We find $\RDv$ ranging from 0.02 to 0.16, while $\RDhco$ is in the range 0.002--0.052. The resulting deuterium fractions align well with values reported in the literature in individual low-mass prestellar and protostellar envelopes (e.g. \citealt{Jorgensen04, Crapsi05, Emprechtinger09}).

Fig.~\ref{fig:Ratios} also displays the spatial distribution of the $N(\rm{mol})$ ratios between \ce{N2H+} and \ce{HCO+} ($\Rhn$) and between \ce{N2D+} and \ce{DCO+} ($\Rdd$). The uncertainties on $N(\rm{mol})$, in turn, result in a final uncertainty of $\sim$23 per cent for all ratios presented in Fig.~\ref{fig:Ratios}. Both ratios exhibit a global radial gradient, increasing with distance from the central protostars A1 and A2 towards the outer envelope. The $\Rhn$ increases from 0.1 in the warmer inner regions ($T_{\rm gas}\gtrsim$30~K) up to 2.3 in the colder layers of the envelope ($T_{\rm gas}\lesssim$20~K). Similarly, $\Rdd$ varies from 0.2 to 7.1 in the outermost envelope regions. This outward increase indicates that N-bearing species become more abundant relative to C-bearing ones in the outer, colder layers of the system. This behaviour will be discussed in detail in Sect.~\ref{sec:discussion}.

\subsection{N$_2$ column density, uncertainties, and caveats}\label{sec4.3:N2_caveats} 
Figs~\ref{fig:mainmaps}a and b show the map of $N$(\ce{N2}) and \ce{N2}/\ce{CO} obtained applying equations~(\ref{eq:N2fromH}) and (\ref{eq:Ne}) towards the IRAS~4A system. Since the method can be applied only where all molecular ions are detected probing the same kinematical components, the regions shown in Fig.~\ref{fig:mainmaps} are dictated by the extent of the N$_2$H$^+$ emission that is the most compact (see Fig.~\ref{fig:Ncol_molN2}). Since there is no spatial overlap between the two velocity components (App.~\ref{App:results}), they are shown in the same map.

In order to evaluate the variation of the \ce{N2}/\ce{CO} ratio with the temperature, we defined 12 beam-sized circular regions to sample the maps in Figs~\ref{fig:mainmaps}a and b.
The regions were selected to cover the areas where all tracers have been detected above 7$\sigma$ plus two additional regions (labelled 9 and 10) where the \ce{N2H+} is detected at 4$\sigma$ to obtain a measurement of \ce{N2}/\ce{CO} at $T_{\rm dust}\sim$24--25~K. The regions are shown in Fig.~\ref{fig:mainmaps}c and their coordinates and the median values of each quantity entering into equations~(\ref{eq:N2fromH}) and~(\ref{eq:Ne}) are listed in Tab.~\ref{tab:medianregions}.
The resulting median values of \ce{N2}/\ce{CO} versus $T_{\rm dust}$ are shown in Fig.~\ref{fig:scatter}.
In this figure the errors on $T_{\rm dust}$ are 6\% (see Sect.~\ref{sec4.1:NH2_obs}), while to derive the errors on \ce{N2}/\ce{CO} we performed a Monte Carlo (MC) simulation with 50\,000 realisations. This allows us to evaluate how observational uncertainties propagate onto the output of equations~(\ref{eq:N2fromH}) and~(\ref{eq:Ne}). For each observational parameter, we assumed a Gaussian distribution centred on its median value from Tab.~\ref{tab:medianregions}, with standard deviations equal to the errors in Sect.~\ref{sec:results}. 
From these distributions, the MC simulation randomly extracted the input values for Eq.~(\ref{eq:N2fromH}) and~(\ref{eq:Ne}). 
The resulting $N$(\ce{N2}) and associated uncertainties were defined as the median and the $16\mathrm{th}\text{--}84\mathrm{th}$ percentile range of the computed distribution, yielding a typical propagated observational uncertainty of $\sim$30\%.

The errors derived in this way do not include systematic effects associated with the LTE and optically thin assumptions, the adopted reaction rate coefficients, isotopic ratios, and possible chemical and physical stratification along the LoS (Sect.~\ref{sec:methodN2}). 
For this reason, as an additional test, we individually varied the medians of each parameter in equations~(\ref{eq:N2fromH}) and~(\ref{eq:Ne}) by $\pm 50$ per cent. This allowed us to identify the parameters that most critically affect $N$(N$_2$), and to simulate the impact of the aforementioned systematic effects, such as a variation in the assumed isotopic ratios (Sect.~\ref{sec4.2:Ncol_obs}).
We found that $N(\ce{N2})$ varies approximately in proportion to $\Rhn$ and $N(\ce{CO})$, with a fractional change in either parameter producing a comparable fractional change in $N(\ce{N2})$.
Therefore, varying [$^{12}$C/$^{13}$C] from 45 to 75 \citep[][]{Jacob20} translates into an uncertainty of 25 per cent in $N$(\ce{N2}).
Finally, in Eq.~(\ref{eq:Ne}), the most sensitive parameter is $N(\ce{H2})$, which introduces a 60 per cent variation in $N(\ce{e-})$. 
However, such a significant change results in a negligible variation ($<$2 per cent) of $N(\ce{N2})$, making our methodology virtually independent of the uncertainties in the parameters governing $N(\ce{H2})$.

Fig.~\ref{fig:scatter} shows that \ce{N2}/\ce{CO} decreases with increasing temperature by an order of magnitude, from $\sim$2 at $\sim$18~K to 0.2 at $\sim$25~K. 
In the following, we discuss the crucial information provided by this plot.

\section{Discussion and conclusions}\label{sec:discussion}

\begin{figure} 
\centering
\includegraphics[width=0.85\hsize]{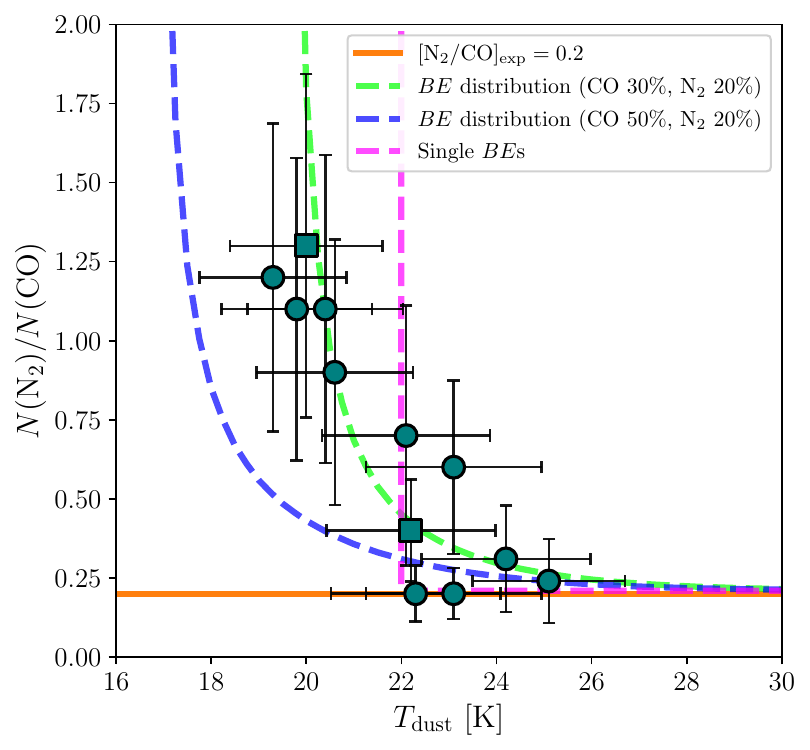}
\caption{\ce{N2}/\ce{CO} ratio as a function of $T_{\rm dust}$ computed in the regions shown in Fig.~\ref{fig:mainmaps}c. 
Circles and squares indicate the regions associated with blue- and redshifted components, respectively. 
Error bars are discussed in Sections~\ref{sec4.1:NH2_obs} and~\ref{sec4.3:N2_caveats}. 
The horizontal orange solid line indicates the expected \ce{N2}/\ce{CO} ratio, based on the gaseous nitrogen and carbon elemental abundances (see Sect.~\ref{sec5.1:N2reservoirs}), while the blue, green, and magenta dashed curves show the expected \ce{N2}/\ce{CO} variation for different $BE$ distributions as described in Sect.~\ref{sec5.2:BE}.}\label{fig:scatter}
\end{figure}

To the best of our knowledge, Fig.~\ref{fig:mainmaps}b presents the first measurement of the gaseous \ce{N2}/\ce{CO} abundance ratio across a cold (18--26 K) molecular environment.
Notably, the IRAS~4A system is a proto-binary system expected to form a solar-like planetary system, providing information on the nitrogen reservoirs of the Proto-Solar Nebula.

In Fig.~\ref{fig:scatter} we report the expected gaseous N$_2$/CO ratio (solid line). Indeed, if the stellar abundances in the solar neighbourhood by \cite{Hinkel14} are taken as reference for the elemental abundances in the local ISM, [N/H] is $6.76\times10^{-5}$ and [C/H] is $2.69\times10^{-4}$.
A small fraction of N is locked in the refractory component of the interstellar grains \citep[e.g.][]{Jenkins09}, so that all nitrogen is expected to be in the gas and volatile phases.
On the other hand, about 40 per cent of carbon is locked in the refractory component of grains \citep[e.g.][]{Jenkins09} while the remaining 60 per cent is in gas and volatiles: essentially all in CO, with a minor fraction in other species (e.g. \ce{CH4} and \ce{CH3OH}). Therefore, if all nitrogen is in $\ce{N2}$, the expected $[{\rm N_2/CO}]_{\rm exp}$ is $\sim$0.2.

The measured \ce{N2}/\ce{CO} and the discovered gradient with $T_{\rm dust}$ provide key information on: (1) the major reservoirs of nitrogen, and (2) the difference in the binding energy between \ce{N2} and \ce{CO}.
We will discuss these two aspects in the following.

\subsection{Major reservoirs of nitrogen}\label{sec5.1:N2reservoirs}
Based on the binding energies of \ce{N2} and \ce{CO} (see Sect.~\ref{sec5.2:BE}), we expect their abundance ratio to remain roughly constant for $T\geq23$--$25~\mathrm{K}$, since both molecules are predominantly present in the gas phase. In these regions, the dominant nitrogen reservoirs are therefore expected to be frozen \ce{NH3} and gaseous N and \ce{N2}. 
The measured $\ce{N2}/\ce{CO}=0.27\pm0.10$ in the 23--25 K range is consistent, within the observational and systematic uncertainties, with the expected value $[\ce{N2}/\ce{CO}]_{\rm exp}\sim0.2$ derived in Sect.~\ref{sec:discussion}. 
This suggests that \ce{N2} is the dominant nitrogen reservoir in this region and, under the adopted assumptions, may account for $\gtrsim$85 per cent of the nitrogen. 
However, it is difficult to determine this fraction precisely and robustly because it depends on the adopted elemental abundances, the assumed fraction of carbon locked in refractory material and of volatile carbon in CO, and the systematic assumptions involved in deriving \ce{N2}/CO.
If we assume the standard $X$(CO) of $\sim$1.6$\times$10$^{-4}$, the derived \ce{N2}/\ce{CO} implies $X$(\ce{N2})$\sim$4.3$\pm$1.6$\times$10$^{-5}$, which is a factor of $\sim$130 higher than $X(\ce{N2})$ reported toward the diffuse cloud HD~124314 \citep{Knauth04} via far-ultraviolet observations with the Copernicus satellite \citep{Lutz79}. The $X$(\ce{N2}) derived in IRAS~4A is consistent with an evolutionary scenario where, in the diffuse phase of the ISM, a significant fraction of the elements is expected to be in atomic form due to the gas column densities which leads to direct exposure of the medium to external UV radiation.

As mentioned in Sect.~\ref{sec1:intro}, atomic N is not observable. 
On the other hand, ammonia can be observed in the radio when it is gaseous and in the IR when it is frozen. 
In the specific case of IRAS~4A, \cite{DeSimone22b} measured an $N$(\ce{NH3})$=$0.6--5$\times 10^{18}$ cm$^{-2}$ towards A1 and A2, with an emitting size of $\sim$0.2~arcsec. When considering the average $N(\ce{H2})$ derived via Eq.~(\ref{eq:N_H2}) in A1 and A2, we find $X$(\ce{NH3})$=$1--7$\times10^{-7}$, namely about 0.2--2 per cent the elemental [N/H]. To our best knowledge, there are no specific observations of iced ammonia towards IRAS~4A since, as most Class 0 protostars, their continuum emission is too weak to be detected in the IR.  
{\it Spitzer} and recent {\it JWST} observations in protostellar sources provide estimates of frozen \ce{NH3} between 6 per cent and 35 per cent with respect to water ice \citep[][]{Oberg11,Kim26}. In the case of IRAS~4A, \cite{Taquet13} measured a gaseous $N(\ce{H2O})$ of 3--5 $\times 10^{19}$~cm$^{-2}$ towards A1 and A2 assuming a size of 0.4~arcsec. When scaled to 0.2~arcsec, the ratio of gaseous [\ce{NH3}]/[\ce{H2O}] in A1 and A2, which should represent that in the solid-state, is $\sim$0.5--3 per cent. 
In both cases, the estimated $X$(\ce{NH3}) does not represent the major reservoir of nitrogen.
Under our assumptions, $\gtrsim$85 per cent of nitrogen is assigned to gaseous \ce{N2} and $\lesssim$2 per cent to frozen \ce{NH3}, suggesting the remaining few per cent may reside in atomic form, qualitatively consistent with theoretical expectations \citep[e.g.][]{LeGal14}. 

\subsection{Difference in the binding energy between \ce{N2} and \ce{CO}}\label{sec5.2:BE}
The rate of thermal desorption of frozen molecules from dust, $k_{\rm des}$, is described by the first-order Polanyi-Wigner equation,
$k_{\rm des} = \nu_{\rm des} \exp (-BE/T_{\rm dust})$,
where $BE$ is the binding energy of a given species on the grains, and $\nu_{\rm des}$ the prefactor. 
Recent studies showed that $BE$, the energy required for an adsorbed species to leave the substrate, depends on the binding site where the species is adsorbed and its orientation. 
As a result, the $BE$ can be described by a single or double Gaussian distribution of values \citep{Ferrero20, Duflot21, Bovolenta22, Bovolenta25, Tinacci22, Tinacci23, Bariosco24, Bariosco25, Groyne25}. 
Likewise, $\nu_{\rm des}$, which is the frequency of oscillation between the adsorbed molecule and the adsorbate, is a function of the species, the grain surface, and $BE$ \citep{Tait05, Minissale22, Pantaleone25}.

It is well known that \ce{N2} has a slightly lower $BE$ than that of \ce{CO}, causing CO to freeze onto the grain mantles at slightly larger temperatures than \ce{N2} \citep[e.g.][]{Sadlej95, BerginLanger97}.
This difference in the $BE$s causes the increase of the \ce{N2H+} abundance where CO freezes out while \ce{N2} is still gaseous, mainly caused by the decrease of the efficiency of reaction R3, which destroys \ce{N2H+} to form CO (the same applies for their deuterated forms). This effect, visible in Figs.~\ref{fig:Ncol_molCO}, \ref{fig:Ncol_molN2}, and~\ref{fig:Ratios}, is well known and has been observed in prestellar cores \citep[e.g.][]{Caselli99, Crapsi05, Maret06} and used to probe CO freeze-out in discs (e.g. \citealt{Qi23}) and in protostars (e.g. \citealt{Anderl16}).
This is, however, the first time that we demonstrate that this effect is due to a smooth increase of the \ce{N2}/CO with decreasing temperature (Fig.~\ref{fig:scatter}), in the region where CO starts to freeze-out while \ce{N2} is still in gas phase.

In addition, in the following we show that the observed temperature dependence of the \ce{N2}/CO gradient is consistent with a difference in the $BE$ distribution of the two molecules on amorphous water surface (AWS) \textit{and} the number of molecules adsorbed in each $BE$ site, namely the binding sites population.
Since the total number of \ce{N2} and \ce{CO} molecules is lower than the number of binding sites available on the grain icy mantles (because both species are less abundant than frozen \ce{H2O}), at steady state only the highest $BE$ sites will be populated, as discussed in \cite{Saury26}.
Briefly, molecules are constantly adsorbed and desorbed: thus, a molecule initially in a low $BE$ site will desorb into the gas phase and subsequently readsorb onto a new site with a probability governed by the $BE$ distribution.
With time, therefore, the low $BE$ sites will be depopulated in favour of the high $BE$ ones, in those where the $BE$ is large enough that the desorption becomes impossible. 
Therefore, at steady state only the highest $BE$ sites are populated.

Assuming that the CO volatile (gas plus frozen CO) abundance is constant in the region probed by Fig.~\ref{fig:scatter}, the expected gradient of \ce{N2}/\ce{CO} with temperature can be estimated via a simplified model, as explained in the following. 
First, in the region where we measure \ce{N2}/\ce{CO} the densities are $\geq 10^7$ cm$^{-3}$, allowing a steady-state solution (see above).
Second, we adopted the $BE$ distribution of CO on an AWS by \cite{Bovolenta25} \citep[see also][]{Groyne25}, with a peak at 911 K with a dispersion of 292 K, and $\nu_{\rm des}=9.14\times10^{14}$ s$^{-1}$ by \cite{Minissale22} to compute the desorption rate of CO.
Unfortunately, no $BE$ distribution for \ce{N2} has been computed yet.
However, \cite{Ferrero20} calculated the $BE$ of both \ce{N2} and \ce{CO} on a relatively small water-ice surface (with 60 \ce{H2O} molecules), reporting a similar dispersion in the range of $BE$-values for CO and \ce{N2}, with the $BE$ values of \ce{N2} shifted by 250 K.
Given the small dipole moment of CO, it is reasonable to adopt for \ce{N2} (which has zero dipole moment) a slightly narrower (we assumed 200 K) $BE$ distribution than that of CO, shifted by 250 K, and $\nu_{\rm des}=4.51\times10^{14}$ s$^{-1}$ \cite{Minissale22}.

Under these specific assumptions, we computed the balance between absorption and desorption of \ce{N2} and CO as a function of temperature, obtaining three theoretical curves of \ce{N2}/CO versus $T_{\rm dust}$. The curves are shown in Figure~\ref{fig:scatter}: 
the green dashed curve is obtained assuming that 30 per cent and 20 per cent of the binding sites on the grains are populated by CO and \ce{N2}, respectively; 
the blue dashed curve assumes a larger fraction (50 per cent) of sites populated by CO; 
finally, the magenta vertical line is obtained assuming a single $BE$ value for both species (1050~K and 1180~K, for \ce{N2} and CO, respectively, as commonly assumed in astrochemical models; e.g. \citealt{Fayolle16, Oberg23}). 
We emphasise that the curves largely depend on the binding site population of CO, because of the 250 K difference in the \ce{N2} $BE$. 
The comparison of these profiles with the observationally derived \ce{N2}/\ce{CO} values shows that: 
($a$) single values for the $BE$ cannot reproduce the observed gradient; 
($b$) the predicted \ce{N2}/\ce{CO} gradient is strongly impacted by the fraction of CO populated binding sites; 
($c$) the profile obtained assuming 30 per cent of CO populated binding sites reproduces remarkably well the observed \ce{N2}/\ce{CO} gradient. 
Please note that 30 per cent of CO populated binding sites does not imply a 30 per cent frozen CO abundance with respect to water.

To conclude, this simple model shows the potential diagnostic power of the \ce{N2}/\ce{CO} gradient in constraining the CO $BE$ distribution and how the binding sites are populated. 
A similar study can, in principle, be carried out on protoplanetary discs, where the CO and \ce{N2} snowlines are crucial for understanding the carbon and nitrogen abundance of giant exoplanet atmospheres \citep[e.g.][]{Oberg2011-CNplanets,Molliere2022-planets}.

\section*{Acknowledgements}
This work is dedicated in memory of Prof. Claudine Kahane. The authors thank the Referee, Prof.~Paul~T.~P.~Ho, for carefully reading the manuscript and for providing important suggestions, and Dr~E.~Pancino for fruitful discussions and feedback on elemental abundances in nearby stars.
This Letter makes use of the following ALMA\footnote{\url{https://almascience.nrao.edu/alma-data/publication-acknowledgement}} data: ADS/JAO.ALMA\#2018.1.01205.L (PI: S. Yamamoto).
GS and CCe acknowledge support from the French National Research Agency (Investissements d’Avenir ANR-15-IDEX-02) via the ``Origin of Life'' project of Grenoble-Alpes University. GS, LP, and CCo acknowledge financial support under the National Recovery and Resilience Plan (NRRP), Mission 4, Component 2, Investment 1.1, Call for tender No. 104 published on 2.2.2022 by the Italian Ministry of University and Research (MUR), funded by the European Union – NextGenerationEU-Project Title 2022JC2Y93 Chemical Origins: linking the fossil composition of the Solar System with the chemistry of protoplanetary discs – CUP J53D23001600006 – Grant Assignment Decree No. 962 adopted on 30.06.2023 by the Italian Ministry of University and Research (MUR); the project ASI-Astrobiologia 2023 MIGLIORA (F83C23000800005); the INAF-GO 2024 funding ICES, the INAF-GO 2023 funding PROTOSKA (C13C23000770005); the INAF Mini-Grant 2022 ``Chemical Origins'' (PI: L. Podio), and the INAF Minigrant 2023 TRIESTE (PI: G. Sabatini). ALS, CeCe, and CV acknowledge support from ``Physique et Chimie du Milieu Interstellaire'' (PCMI) of INSU Programme National ``Astro'', with contributions from CNRS Physique \& CNRS Chimie, CEA, and CNES. EB was supported by the Next Generation EU funds within the National Recovery and Resilience Plan (PNRR), Mission 4 - Education and Research, Component 2 - From Research to Business (M4C2), Investment Line 3.1 - Strengthening and creation of Research Infrastructures, Project IR0000034 – ``STILES - Strengthening the Italian Leadership in ELT and SKA''. 
MB was supported by the ERC Advanced Grant MOPPEX 833460. LL thanks the support of DGAPA PAPIIT grants IN108324 and IN112820, CONACyT-CF grant 263356, and SECIHTI grant CBF-2025-I-109. YO thanks Grants-in-Aid from the Ministry of Education, Culture, Sports, Science, and Technologies of Japan (25K07367).

\section*{Data Availability}
The raw data are available on the ALMA archive at the end of the proprietary period (ADS/JAO.ALMA\#2018.1.01205.L).

\bibliographystyle{mnras}
\bibliography{Galbib}


\appendix
\section{Data reduction details}\label{App:data}
Table \ref{tab:obs_ALMA} summarises the ALMA Band~3, Band~6 Setup~1 (S1), and Band~6 Setup~2 (S2) observations of the IRAS~4A~system from the FAUST Large Program \citep{Codella21}. The configurations used were C43-4 and C43-7 for Band~3, and C43-3 and C43-6 for Band~6, with the addition of the Atacama Compact Array (ACA) for Band~6 Setup~2. Assuming a source distance of 299~pc (Sect.~\ref{sec1:intro}), the maximum recoverable scale is 24~arcsec ($\sim$7200 au) in Band~3, and 10--11~arcsec ($\sim$3000--3300 au) in Band~6. Observations were carried out with precipitable water vapor $\lesssim 3.0$ mm, around the phase centre $\alpha_{\rm ICRS}= {\rm 03^{h}29^{m}10.^{s}54}$, $\delta_{\rm ICRS} = {\rm +31^\circ13\arcmin30\farcs9}$.

Line observations were conducted using spectral windows (SPWs) with a bandwidth ($\Delta\nu$) of 58.6~MHz, corresponding to a velocity coverage of $\sim$175~km~s$^{-1}$ (Band~3), $\sim$78~km~s$^{-1}$ (Band~6 Setup~1), and $\sim$70~km~s$^{-1}$ (Band~6 Setup~2). The frequency resolution ($\delta\nu$) is 61~kHz in Band~3 ($\sim$0.18~km~s$^{-1}$) and 122~kHz in both Band~6 setups ($\sim$0.16~km~s$^{-1}$ for Setup~1 and $\sim$0.14~km~s$^{-1}$ for Setup~2). Additional broad SPWs were used for thermal dust continuum observations. Table \ref{tab:line_properties} summarises the properties and the spectroscopic data of the tracers analysed in this Letter.

Raw data were processed via the FAUST-modified CASA pipeline (Pipeline-CASA56-P1-B) for $T_{\rm sys}$ correction and spectral normalisation, using CASA version 5.6.1-8 \citep{CASA_Team_22}. Line-free channels were identified manually across all windows to construct the continuum models. Phase and amplitude self-calibration on the continuum channels improved the signal-to-noise ratio by a factor of five. The same procedure was applied to combine the 12-m and ACA data, correcting for position offsets and flux alignment. Final images were reconstructed with the mtmfs algorithm (nterms=2) and primary-beam corrected. We refer to \cite{ChandlerSUB} for a comprehensive description of the ALMA-FAUST pipeline and data products.

\begin{table}
	\caption{FAUST observations of the \IRASFAUST~system.}\label{tab:obs_ALMA}
	\setlength{\tabcolsep}{3.5pt} 
	\renewcommand{\arraystretch}{1.0}
	\centering
	\begin{tabular}{l|c|cc}
		\hline
		Fields & Band~3 & \multicolumn{2}{c}{Band~6} \\
		& & Setup 1 & Setup 2 \\
		\hline
		$\nu$~range (GHz)                        &  93--108           & 216--234 & 244--262\\
		Configurations                           &  C43-4, C43-7      & \multicolumn{2}{c}{C43-3, C43-6 (ACA)}\\
		$b_{\rm min}$-$B_{\rm max}$              &  15--3600~m        & \multicolumn{2}{c}{9--2500~m (9--45~m)} \\
		Antennas$^{\rm (a)}$                         &  48--50                & \multicolumn{2}{c}{45--50 (10--12)}\\
		\multirow{2}{*}{$\Delta\nu^{\rm (b)}$}       & 58.6~MHz           & \multicolumn{2}{c}{58.6~MHz} \\
		                                         & (175~km~s$^{-1}$)  & (78~km~s$^{-1}$)   & (70~km~s$^{-1}$) \\
		\multirow{2}{*}{$\delta\nu^{\rm (b)}$}       & 61~kHz             & \multicolumn{2}{c}{122~kHz} \\ 
		                                         & (0.18~km~s$^{-1}$) & (0.16~km~s$^{-1}$) & (0.14~km~s$^{-1}$) \\ 
		$\langle\theta_{\rm MRS}\rangle$$^{\rm (c)}$ &  24$\arcsec$       & 11$\arcsec$        & 10$\arcsec$ \\
        $\langle\theta_{\rm res}\rangle$         & \multicolumn{3}{c}{see Tab.~\ref{tab:line_properties}} \\
		\multirow{2}{*}{Calibrators}             & \multicolumn{3}{c}{J0237+2848, J0336+3218, J0237+2848} \\
		                                        & \multicolumn{3}{c}{J0238+1636, J0423-0120, J0510+1800} \\
		\hline	
	\end{tabular}\\
    \begin{flushleft} $^{\rm (a)}$ Parentheses indicate ACA antennas (Band~6 Setup~2 only); ranges reflect multiple execution blocks. $^{\rm (b)}$ $\Delta\nu$ and $\delta\nu$ are the bandwidth and spectral resolution of the line SPWs. $^{\rm (c)}$ Band-averaged maximum recoverable scale: $\theta_{\rm MRS} \approx 0.6\lambda/L_{\rm min}$. Synthesised beams (Tab.~\ref{tab:line_properties}) and $\theta_{\rm MRS}$ refer to the combined 12~m configurations, including ACA when available.\end{flushleft}
\end{table}

\begin{table*}
	\caption{Properties of the lines detected towards the NGC~1333 IRAS~4A~system.}\label{tab:line_properties}
	\setlength{\tabcolsep}{10pt}
	\renewcommand{\arraystretch}{1}
	\renewcommand{\tabcolsep}{3pt}
	\centering
	\begin{tabular}{l|cccccc|ccc}
		\hline
		Transitions & $\nu^{\rm (a)}$ & $E_{\rm up}^{\rm (a)}$ & $\log_{10}(A_{\rm ul})^{\rm (a)}$ & $g_{\rm u}^{\rm (a)}$ & $\delta V_{\rm chan}$ & $n_{\rm cr}^{\rm (b)}$ & Beam (PA) & rms & FAUST \\
        & (MHz) &   (K)    & (s$^{-1}$)  & & (km s$^{-1}$) & (10$^4$~cm$^{-3}$) & ($\arcsec$ $\times$ $\arcsec$ (°)) & (mJy~beam$^{-1}$) & Band (setup)\\
		\hline
            $\mathrm{N_2H^+}$~(1--0)     &  93176.260 &  4.47 & $-4.44$ &  3 & 0.20 & 13.4--16.5 & 0\farcs43$\times$0\farcs28~(17.75°)   & 1.0 & Band 3 \\
            $\mathrm{DCO^+}$~(3--2)      & 216112.582 & 20.74 & $-3.12$ &  7 & 0.16 & 49.3--58.0 & 0\farcs26$\times$0\farcs18~(-8.50°)   & 1.5 & Band 6 (S1) \\
            $\mathrm{C^{18}O}$~(2--1)    & 219560.350 & 15.81 & $-6.22$ &  5 & 0.16 & 0.3--0.4 & 0\farcs26$\times$0\farcs17~(-5.40°)     & 1.6 & Band 6 (S1) \\
            $\mathrm{N_2D^+}$~(3--2)     & 231321.828 & 22.20 & $-3.15$ & 63 & 0.15 & 13.2--17.8 & 0\farcs24$\times$0\farcs16~(-5.18°)   & 2.5 & Band 6 (S1) \\
            $\mathrm{H^{13}CO^+}$~(3--2) & 260255.339 & 24.98 & $-2.87$ &  7 & 0.15 & 76.1--90.7 & 0\farcs$20\times$0\farcs16~(-23.56°)  & 2.8 & Band 6 (S2) \\
		\hline	
	\end{tabular}\\
\begin{flushleft} $^{\rm (a)}$ Spectroscopic data from the Excitation of Molecules and Atoms for Astrophysics (EMAA) database \citep[][]{Faure25}, updated for N$_2$H$^+$ and N$_2$D$^+$ following \citet{Redaelli2019}; $^{ \rm (b)}$ Critical densities are computed using downward collisional rates taken from \cite{Dagdigian22} for C$^{18}$O, \cite{Denis-Alpizar20} for \ce{H^{13}CO+} and \ce{DCO+}, \cite{Balanca20} for \ce{N2H+}, and \cite{Lin20} for \ce{N2D+}, and derived at 10~and 30~K (left and right values, respectively).\end{flushleft}
\end{table*}

\section{Derivation of the equations to infer N$_2$ and electron density}\label{App:derivation}

This section provides the derivation of the equations reported in Sect.~\ref{sec:methodN2} used for quantifying the \ce{N2}/\ce{CO} abundance ratio. The method is based on the steady-state solution of the set of 8 reactions that involve the formation and destruction of \ce{H3+}, \ce{H2D+}, \ce{HCO+}, \ce{DCO+}, \ce{N2H+}, and \ce{N2D+}, all reported in Tab.~\ref{tab:reactions} with the relevant rate constants.

In the following, we write the steady-state equations that regulate the formation and destruction of these molecules in terms of number densities, indicated by square brackets (e.g. \ce{[H3+]}).

$\bullet$ {\bf Equation~(\ref{eq:N2fromH}): \ce{N2}/\ce{CO}.} Eq.~(\ref{eq:N2fromH}) is derived considering the set of reactions R1--R3, R6, and R7 of Tab.~\ref{tab:reactions}, which describe the formation and destruction of \ce{N2H+} and \ce{HCO+}, respectively.
At steady-state it holds:
\begin{equation}
    k_1 \ce{[H3+]} \ce{[N2]} = \ce{[N2H+]} \left(\beta_1 \ce{[e^-]} + k_3 \ce{[CO]} \right)\label{eq:N2H+steady}    
\end{equation}
\begin{equation}
    k_2 \ce{[H3+]} \ce{[CO]} = \beta_2\ce{[HCO+]}\ce{[e^-]} - k_3 \ce{[N2H+]} \ce{[CO]} \label{eq:HCO+steady}
\end{equation} 
For reactions of \ce{H2D+} with \ce{N2} and CO, we assume statistical branching, with $f_{\rm D}$=1/3 for deuteron transfer and $f_{\rm H}$=2/3 for proton transfer. We assume the same branching fractions for the reactions with \ce{N2} and CO, but these common factors cancel in the derivation of the \ce{N2}/CO ratio. Eq.~(\ref{eq:N2fromH}) is obtained by dividing \ce{[N2]} (from Eq.~\ref{eq:N2H+steady}) over \ce{[CO]} (from Eq.~\ref{eq:HCO+steady}) and introducing:
\begin{equation}
\Rhn =\frac{\ce{[N2H+]}}{\ce{[HCO+]}}=\frac{N(\ce{N2H+})}{N(\ce{HCO+})}.
\end{equation}
In this equation, we assumed that \ce{N2H+} and \ce{HCO+} are cospatial along the LoS. 
Possible variations in temperature, density, and CO depletion within the protostellar envelope contribute to a systematic uncertainty of this approximation. 
For deuterated species, a similar framework applies. We consider reactions involving N$_2$D$^+$ and DCO$^+$:
\begin{equation}
    k_1 \ce{[H2D+]} \ce{[N2]} = \ce{[N2D+]} \left( \beta_1 \ce{[e^-]} + k_3 \ce{[CO]} \right)\label{eq:N2D+steady}    
\end{equation}
\begin{equation}
    k_2 \ce{[H2D+]} \ce{[CO]} = \beta_2\ce{[DCO+]}\ce{[e^-]} - k_3 \ce{[N2D+]} \ce{[CO]} \label{eq:DCO+steady}
\end{equation}
Neglecting other isomers or higher isotopologues of \ce{H3+} does not significantly affect the final results. As for Eq.~(\ref{eq:N2fromH}), and defining: 
\begin{equation}
\Rdd =\frac{\ce{[N2D+]}}{\ce{[DCO+]}}=\frac{N(\ce{N2D+})}{N(\ce{DCO+})},
\end{equation}
we obtain 
\begin{equation} \label{eq:N2fromD}
    \frac{\ce{N2}}{\ce{CO}} = \Rdd~\frac{k_2}{k_1}
          \frac{\beta_1 ~N({\rm e^-}) + k_3 ~N(\ce{CO})}{\beta_2 ~N({\rm e^-}) - \Rdd ~k_3~N(\ce{CO})} .
\end{equation}
\noindent Under these assumptions, equations~(\ref{eq:N2fromH}) and~(\ref{eq:N2fromD}) provide an average \ce{N2}/CO ratio representative of the material sampled along the LoS, rather than strictly local abundance ratios.

$\bullet$ {\bf Equation~(\ref{eq:Ne}): N(e).}
Eq.~(\ref{eq:Ne}) is derived considering reactions describing the formation and destruction of \ce{H2D+} (i.e. R1b, R2b, R4, R5, and R8 of Tab.~\ref{tab:reactions}). Regarding the steady state, it holds:
\begin{equation}
    k_4 \ce{[H3+]}\ce{[HD]} = \ce{[H2D+]} 
               \left( \beta_3 \ce{[e^-]} + k_1 \ce{[N2]} + k_2 \ce{[CO] + k_5\ce{[H2]}} \right)
\end{equation}
where $k_5 = 2\times k_4~{\rm exp}({-\gamma/T})$, $\gamma$ being the value in R5 of Tab.~\ref{tab:reactions}.

\section{Adopted rate constants}\label{appendix:rate_constants}
We reviewed the literature and adopted the most up-to-date rate constants of the reactions listed in Tab.~\ref{tab:reactions}.

\subsection{Reactions with \ce{H3+} and \ce{H2D+}}\label{App:reactions}

\subsubsection{Formation of \rm{\ce{N2H+}}}
To our best knowledge, there are no recent studies of the reaction \ce{H3+ + N2 -> N2H+ + H2}.
The most recent one is by \cite{Marquette1989}, who measured the rate constants at 30 K with the CRESU technique.
They obtained the value reported in Tab.~\ref{tab:reactions}, and we assumed it to be constant between the temperature range of interest of the present work, i.e. 10--40 K.
We also assumed the same rate constants for the reaction with \ce{H2D+}, \ce{H2D+ + N2 -> N2H+ + H2}, following the discussion in the next subsection.

\subsubsection{Formation of \rm{\ce{HCO+}}}
The rate constants of reactions \ce{H3+ + CO -> HCO+ + H2} and \ce{H2D+ + CO -> DCO+ + H2} have been the target of several studies in the past. 
The most recent work is the theoretical study by \cite{Saito21}, who derived the rate constants in the range 50--320 K via Ring Polymer Molecular Dynamics (RPMD) and compared them with previous theoretical and experimental studies. 
We fitted their rate constants (listed in their Supporting Information) to derive the $\alpha$, $\beta$, and $\gamma$ reported in Tab.~\ref{tab:reactions}, assuming that there is no isotopologue effect.
Lacking measurements or calculations at lower temperatures, we extrapolated the rate constants following the fit of $\alpha$, $\beta$, and $\gamma$ in the 50--320 K range, although we are aware that this is potentially incorrect \citep[e.g.][]{Florescu-Mitchell06}. However, we notice that the value extrapolated at 30 K ($1.04\times10^{-9}$ cm$^{-3}$s$^{-1}$) compares well with that measured by \cite{Marquette1989} which includes the two channels with the formation of \ce{HCO+} and \ce{COH+} ($1.7\times10^{-9}$ cm$^{-3}$s$^{-1}$).

\subsubsection{Formation and destruction of {\rm \ce{H2D+}} via {\rm \ce{H3+ + HD}} and {\rm \ce{H2D+ + H2}}}
Being so central in the transmission of deuterium atoms from HD to other molecules, the reactions \ce{H3+ + HD -> H2D+ + H2} and \ce{H2D+ + H2 -> H3+ + HD} have been studied for almost five decades.
The most recent study is that by \cite{Hugo09} and \cite{Jimenez-Redondo2024}, and we adopted their rate constants assuming a fully \ce{p-H2} gas. 
The efficiency of reaction R5 (i.e. \ce{H2D+ + H2}) is governed by the \ce{H2} ortho-to-para ratio \citep[OPR; e.g.][]{Flower06}, since the 170 K internal energy of \ce{o-H2} can contribute to overcome the 232 K endothermicity of the reaction. 
Under the temperature and density ranges explored in this work, several observational and theoretical studies of the \ce{H2}-OPR in both prestellar and protostellar environments report typical values below $10^{-3}$ \citep[e.g.][]{Troscompt2009-H2OPR,Lupi21, Furuya26}, supporting our assumption.

\subsection{Proton transfer \ce{N2H+ + CO}}
To our best knowledge, there are no recent studies of the reaction \ce{N2H+ + CO -> HCO+ + N2} and, hence, we adopted the one by \cite{Bohme80}, who measured it at room temperature and assumed it to be constant down to the temperature range of interest of the present work.

\subsection{Dissociative recombinations}
The rate constants for the recombination of \ce{N2H+} and \ce{HCO+} ($\beta_1$ and $\beta_2$ of Tab.~\ref{tab:reactions}) were recently measured in the 80--240 K range by \cite{Shapko20} and \cite{Kassayova25}, respectively, using a stationary afterglow (SA) in conjunction with cavity ring-down spectroscopy (CRDS). 
Lacking measurements or computations at lower temperatures we extrapolated the rate constants following the fit of $\alpha$, $\beta$, and $\gamma$ in the 80--240 K range, which provides a very low dependence on the temperature for the \ce{N2H+} recombination rate constants, 
although we are aware that this is potentially dangerous \citep[e.g.][]{Florescu-Mitchell06}.

For the \ce{H2D+} recombination reaction rate constants, we adopted those recently measured and computed by \citet{Znotins25} for \ce{D2H+ + e^-} in the 10--100 K temperature range. 
Indeed, \citet{Plavsil17} showed that the rate constants of the dissociative recombination of \ce{H2D+} and \ce{D2H+ + e^-} in the 80--240 K range, obtained via the stationary afterglow (SA) in conjunction with cavity ring-down spectroscopy (CRDS) technique, are practically the same.
Furthermore, the rate constants by \citet{Plavsil17} are in agreement with the new derivation by \citet{Znotins25} in the 80--240 K range.

\section{Molecular column densities and abundance ratios}\label{App:results}
\begin{figure}
\centering
\includegraphics[width=0.9\hsize]{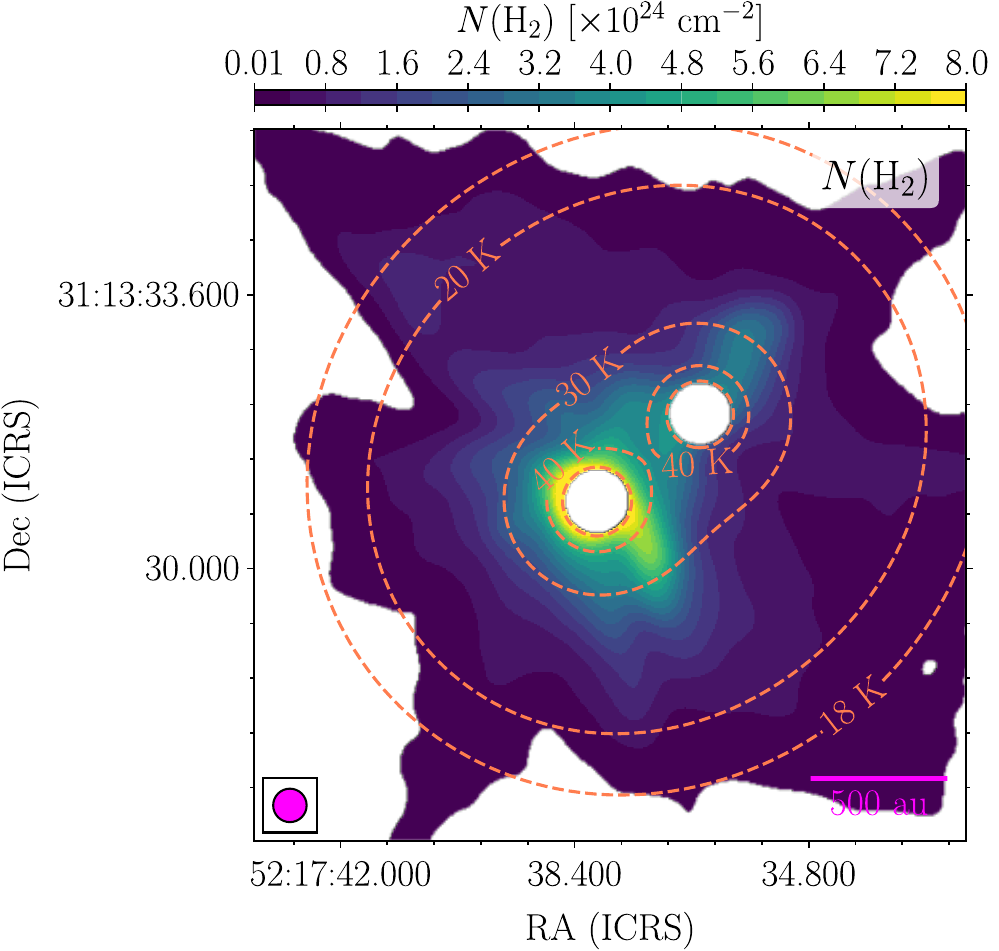}
\caption{Map of the column density of \ce{H2} towards NGC 1333 IRAS 4A. $N$(\ce{H2}) is obtained from the map of the continuum at 1.3~mm masked at $5\sigma$ (with $\sigma = 0.17$~mJy~beam$^{-1}$; see Sect.~\ref{sec2:data}) following the procedure explained in Sect.~\ref{sec4.1:NH2_obs}. Dashed contours mark the iso-temperature levels at 18, 20, 30, 40, and 50~K. The ALMA synthesised beam is displayed in magenta in the bottom-left corner, while the scalebar is shown in the bottom-right corner.}\label{fig:N-H2}%
\end{figure}

\begin{figure*}
\centering
\includegraphics[width=0.85\hsize]{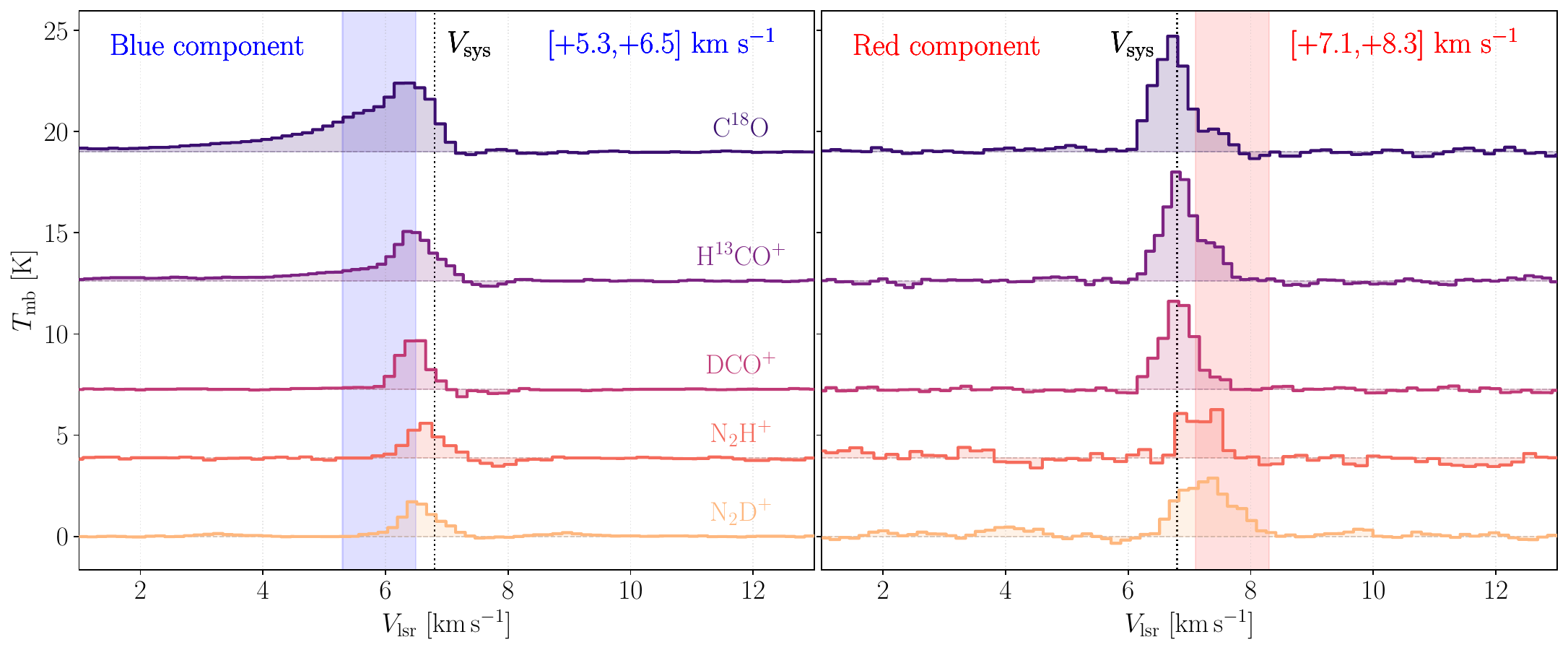}
\caption{Spectra of the emission lines listed in Tab.~\ref{tab:line_properties}, extracted at the position of the ${\rm N_2H^+}$ emission peaks in the NW and SE. The extraction regions have an equivalent area of ten beams. Vertical lines indicate the IRAS~4A systemic velocity: $V_{\text{sys}}$ of $+6.8\text{ km s}^{-1}$ \citep{Choi01}.}\label{fig:spectra}%
\end{figure*}

\begin{figure*}
\centering
\includegraphics[width=0.85\hsize]{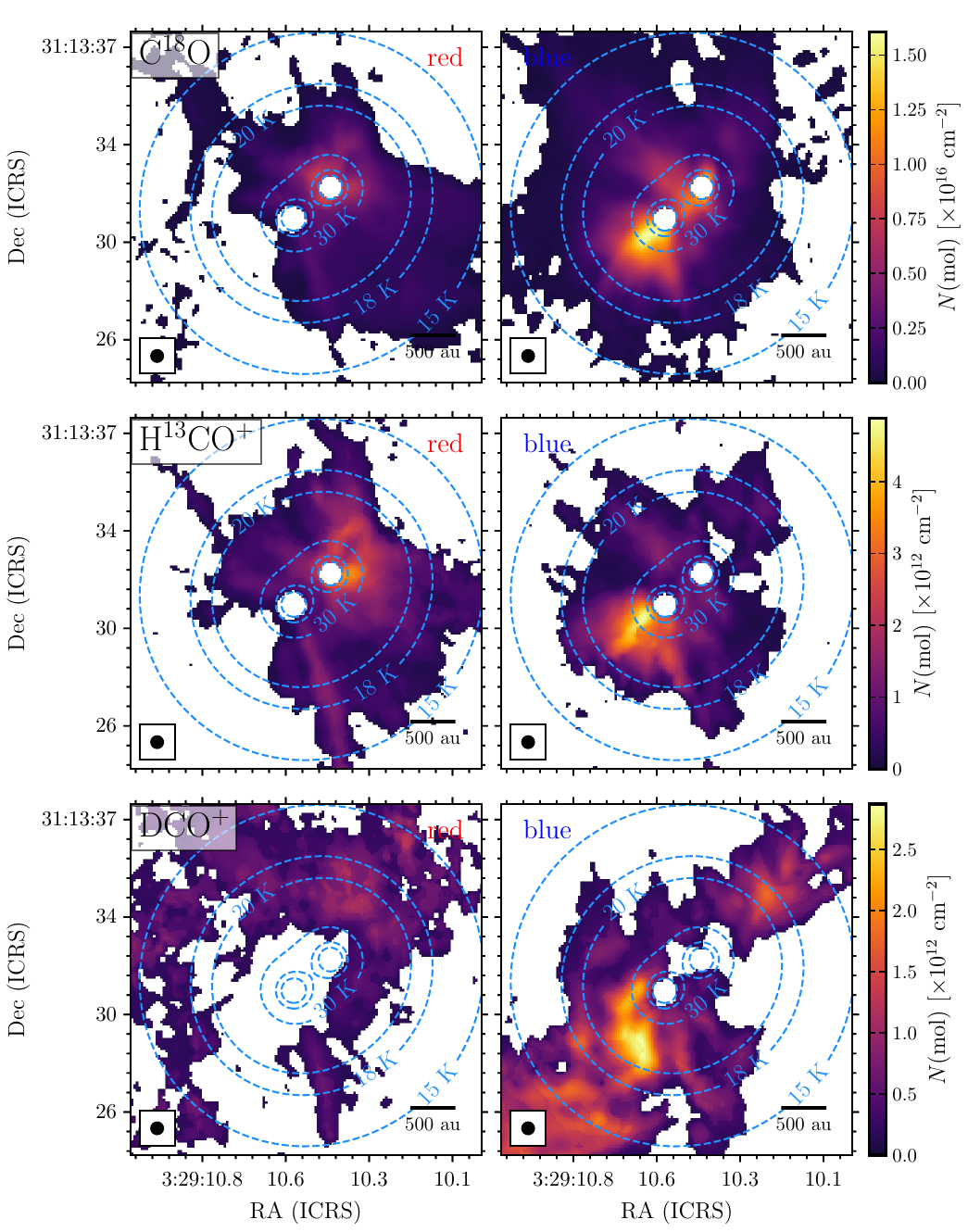}
\caption{Column density maps of (a) C$^{18}$O, (b) H$^{13}$CO$^+$, and (c) DCO$^+$ towards IRAS~4A. For each molecule, the left and right panels show the column density derived from the 0th~moment maps obtained masking at 7$\sigma$ and integrating on the red- and blueshifted velocity ranges, respectively (see Fig.~\ref{fig:spectra}). Dashed contours mark the iso-temperature levels at [15, 18, 20, 30, 40, 50]~K. The maps are masked for $T_{\rm gas} >50$ K, to exclude regions where the method cannot be applied. A reference spatial scale of 500~au and the synthesised beam size are indicated in the bottom-left and bottom-right corners, respectively.}\label{fig:Ncol_molCO}%
\end{figure*}

\begin{figure*}
\centering
\includegraphics[width=0.85\hsize]{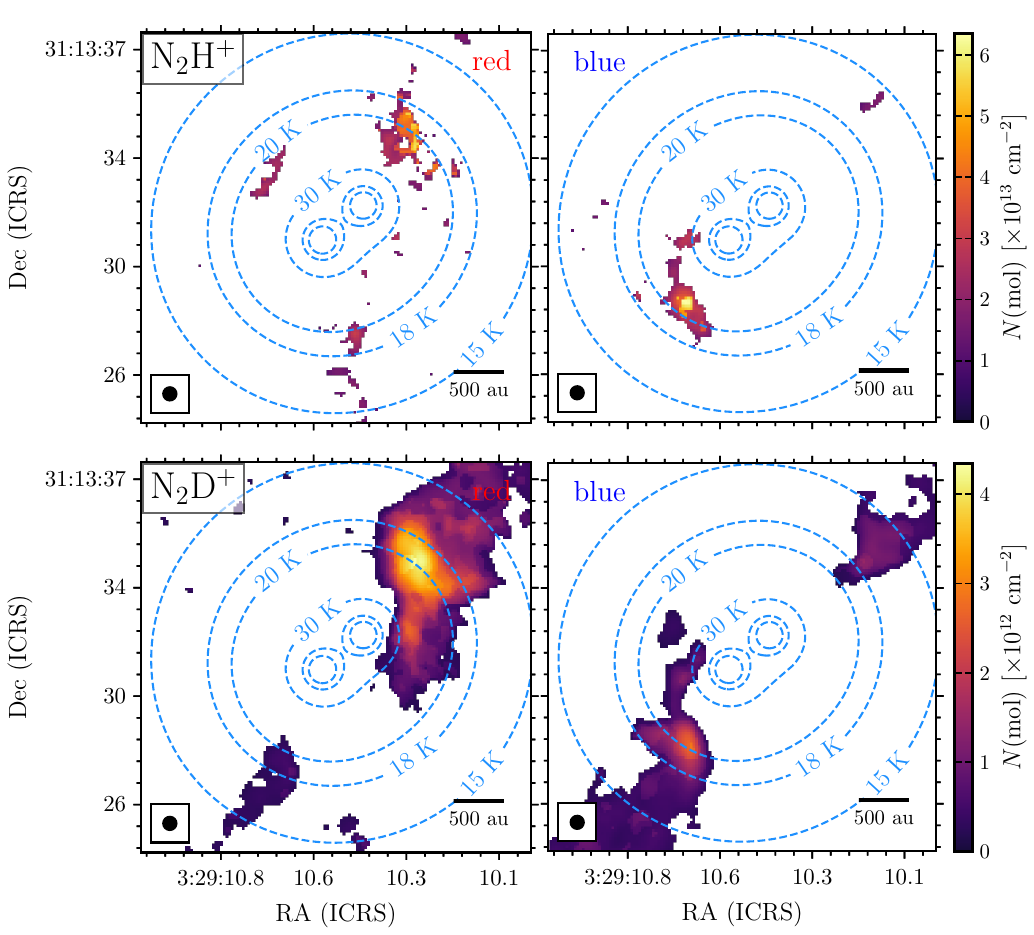}
\caption{Same as Fig.~\ref{fig:Ncol_molCO} for the remaining tracers reported in Tab.~\ref{tab:line_properties}: N$_2$H$^+$ and N$_2$D$^+$.}\label{fig:Ncol_molN2}%
\end{figure*}

Figure~\ref{fig:N-H2} shows the column density map of H$_2$ derived from the FAUST Band~6 continuum map as discussed in Sect.~\ref{sec4.1:NH2_obs}. 
The column density maps of the detected molecular species are inferred from intensity maps integrated (0th~moment) on the red- and blueshifted velocity range defined in Fig.~\ref{fig:spectra}, and are shown in Figs.~\ref{fig:Ncol_molCO} and \ref{fig:Ncol_molN2}.
The velocity ranges in Fig.~\ref{fig:spectra} are selected to avoid the emission close to systemic velocity which could suffer from absorption by cold material along the LoS, filtering-out, and optical depth effects that are plausibly impacting different tracers in different ways (see Sect.~\ref{sec4.2:Ncol_obs}). Furthermore, within these chosen velocity ranges, the lines are optically thinner with respect to the emission at systemic velocities, thereby minimising any uncertainties in the column density estimates caused by line opacity. At the same time, excluding the very high-velocity emission associated with the C$^{18}$O and H$^{13}$CO$^+$, we applied our methods in regions which are not affected by the outflows, where recombination with charged grains may partially affect the chemistry of the considered ions.

\begin{figure*}
\centering
\includegraphics[width=0.79\hsize]{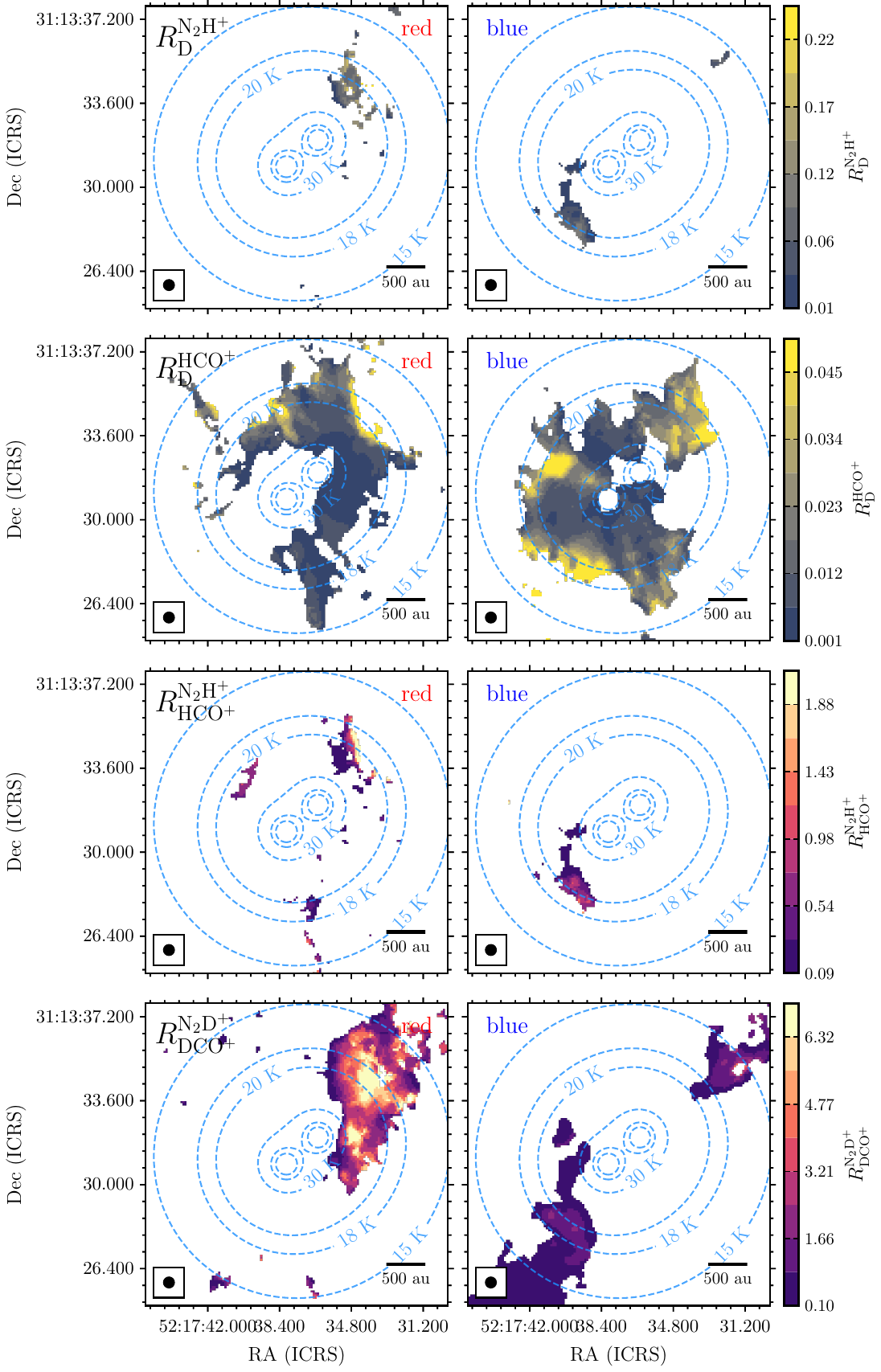}
\caption{Maps of column density ratio in the red- (left) and blueshifted (right) velocity ranges (see Fig.~\ref{fig:spectra}). From top to bottom: deuteration fractions $R_{\rm D}^{\rm N_2H^+} = N(\ce{N2D+})/N(\ce{N2H+})$ and $R_{\rm D}^{\rm HCO^+} = N(\ce{DCO+})/N(\ce{HCO+})$, $R^{\rm N_2H^+}_{\rm HCO^+} = N(\ce{N2H+})/N(\ce{HCO+})$, and $R^{\rm N_2D^+}_{\rm DCO^+} = N(\ce{N2D+})/N(\ce{DCO+})$. Dashed contours mark the iso-temperature levels as in Fig.~\ref{fig:Ncol_molCO}. The maps are masked for $T_{\rm gas} >50$ K, to exclude regions where the method cannot be applied. A reference spatial scale of 500~au and the synthesised beam size are indicated in the bottom-right and bottom-left corner of each panel, respectively.}
\label{fig:Ratios}%
\end{figure*}

The column density ratios, $\RDv$, $\Rhn$, and \ce{DCO+}/\ce{HCO+} and \ce{N2D+}/\ce{DCO+}, are shown in Fig.~\ref{fig:Ratios}. For clarity, in the $N(\rm{mol})$ maps, we masked the regions with $T_{\rm gas} > 50$~K, where the method cannot be applied (see Sect.~\ref{sec:methodN2}).

\begin{table*}
  \centering
  \setlength{\tabcolsep}{3.5pt}
  \caption{Median values derived from circular regions with an area equal to the synthesised beam and centred on the coordinates given below (see Sect.~\ref{sec:discussion}, Figs.~\ref{fig:mainmaps}c, and~\ref{fig:scatter}). The last column indicates whether a region is part of the red (R) or blue (B) components. We also added two points associated with a $\sim$4$\sigma$ detection in \ce{N2H+} (--) to extend our analysis up to $\sim$25~K.}
  \label{tab:medianregions}
  \begin{tabular}{ccccccccccc}
    \hline\hline
    ID &   $\alpha_{\rm ICRS}$ & $\delta_{\rm ICRS}$ & $T_{\mathrm{dust}}$ & $N(\mathrm{H}_2)$ & $N(\mathrm{CO})$ & $R_{\mathrm{D}}$ & $R_{\mathrm{H}}$ & $N(\mathrm{N}_2)$ & \multirow{2}{*}{$\frac{N(\rm{N_2})}{N(\ce{CO})}$} & Component\\
              & [hh:mm:ss.ss] & [dd:mm:ss.ss] &        [K]          &   [$\times 10^{23}$~cm$^{-2}$]       &   [$\times 10^{18}$~cm$^{-2}$] & [$\times 10^{-2}$] &  [$\times 10^{-1}$]& [$\times 10^{18}$~cm$^{-2}$]&   &          \\
    \hline
    1         & 03:29:10.68   & +31:13:29.81  & $23.1\pm1.4$ & $3.7 \pm 0.4$ & $3.5 \pm 0.6$ & $3.0 \pm 0.7$ & $1.3\pm 0.3$ & $0.7 \pm 0.2$ & $0.19\pm0.07$ & B\\
    2         & 03:29:10.67   & +31:13:29.30  & $22.3\pm1.3$ & $3.4 \pm 0.4$ & $3.5 \pm 0.6$ & $3.0 \pm 0.7$ & $1.3\pm 0.3$ & $0.7 \pm 0.2$ & $0.19\pm0.07$ & B\\
    3         & 03:29:10.65   & +31:13:28.99  & $22.2\pm1.3$ & $4.7 \pm 0.6$ & $3.2 \pm 0.5$ & $4.0 \pm 0.9$ & $4.0\pm 0.9$ & $2.1 \pm 0.6$ & $0.66\pm0.23$ & B\\
    4         & 03:29:10.67   & +31:13:28.59  & $20.4\pm1.2$ & $3.5 \pm 0.4$ & $1.6 \pm 0.3$ & $6.0 \pm 1.4$ & $6.7\pm 1.5$ & $1.7 \pm 0.5$ & $1.06\pm0.37$ & B\\
    5         & 03:29:10.63   & +31:13:28.63  & $21.5\pm1.3$ & $4.4 \pm 0.5$ & $2.1 \pm 0.3$ & $5.0 \pm 1.2$ & $3.8\pm 0.9$ & $1.3 \pm 0.4$ & $0.62\pm0.22$ & B\\
    6         & 03:29:10.65   & +31:13:28.21  & $19.8\pm1.2$ & $3.3 \pm 0.4$ & $0.9 \pm 0.1$ & $10.0\pm 2.3$ & $6.6\pm 1.5$ & $1.0 \pm 0.3$ & $1.11\pm0.39$ & B\\
    7         & 03:29:10.61   & +31:13:28.23  & $20.6\pm1.2$ & $2.6 \pm 0.3$ & $1.3 \pm 0.2$ & $4.0 \pm 0.8$ & $5.2\pm 1.2$ & $1.1 \pm 0.3$ & $0.85\pm0.30$ & B\\
    8         & 03:29:10.61   & +31:13:27.79  & $19.3\pm1.2$ & $1.8 \pm 0.2$ & $0.9 \pm 0.1$ & $6.0 \pm 1.4$ & $7.4\pm 1.7$ & $1.1 \pm 0.3$ & $1.22\pm0.43$ & B\\
    9         & 03:29:10.71   & +31:13:31.32  & $24.2\pm1.5$ & $5.4 \pm 0.7$ & $2.3 \pm 0.4$ & $2.0 \pm 0.5$ & $2.3\pm 0.5$ & $0.7 \pm 0.2$ & $0.31\pm 0.17$ & --\\
    10        & 03:29:10.67   & +31:13:31.23  & $25.1\pm1.5$ & $6.3 \pm 0.8$ & $2.5 \pm 0.4$ & $2.0 \pm 0.5$ & $2.1\pm 0.5$ & $0.6 \pm 0.2$ & $0.24\pm 0.13$ & --\\
    11        & 03:29:10.37   & +31:13:34.23  & $22.2\pm1.3$ & $3.1 \pm 0.4$ & $1.3 \pm 0.2$ & $5.0 \pm 1.2$ & $2.3\pm 0.5$ & $0.5 \pm 0.2$ & $0.39\pm0.14$ & R\\
    12        & 03:29:10.32   & +31:13:34.62  & $20.0\pm1.2$ & $1.5 \pm 0.3$ & $0.3 \pm 0.1$ & $9.0 \pm 2.1$ & $8.7\pm 2.0$ & $0.4 \pm 0.1$ & $1.33\pm0.47$ & R\\
    \hline
  \end{tabular}
\end{table*}

\bsp	
\label{lastpage}
\end{document}